\documentclass[10pt,a4paper]{article}

\usepackage[T1]{fontenc}
\usepackage[british]{babel}

\usepackage{amsmath,amsthm,amssymb,mathtools}

\IfFileExists{newpxmath.sty}{\usepackage{newpxtext,newpxmath}}{\usepackage{pxfonts}}
\usepackage{bm}

\usepackage[a4paper,hmargin=26mm,vmargin=23mm,headheight=15pt,headsep=8mm,footskip=11mm]{geometry}
\usepackage{microtype}
\usepackage[most]{tcolorbox}
\usepackage{fancyhdr,titlesec,needspace}
\usepackage[hidelinks,unicode,pdfencoding=auto]{hyperref}
\usepackage{bookmark}

\usepackage{biblatex}
\hypersetup{pdftitle={Contextuality is not sufficient for magic state distillation},pdfauthor={Nadish de Silva and Michael Zurel}}
\numberwithin{equation}{section}
\titleformat{\section}{\large\bfseries}{\thesection}{0.7em}{}
\titleformat{\subsection}{\normalsize\bfseries}{\thesubsection}{0.7em}{}
\titleformat{\subsubsection}{\normalsize\itshape}{\thesubsubsection}{0.7em}{}
\titlespacing*{\section}{0pt}{21pt plus 3pt minus 2pt}{8pt}
\titlespacing*{\subsection}{0pt}{15pt plus 2pt minus 1pt}{5pt}
\titlespacing*{\subsubsection}{0pt}{11pt plus 2pt minus 1pt}{4pt}

\fancypagestyle{plain}{\fancyhf{}\fancyfoot[C]{\small\thepage}}
\newtheoremstyle{statement}{0pt}{0pt}{\normalfont}{} {\bfseries}{.}{0.5em}{}
\theoremstyle{statement}
\newtheorem{lemma}{Lemma}[section]
\newtheorem{theorem}[lemma]{Theorem}

\newtheorem{corollary}[lemma]{Corollary}
\newtheorem{definition}[lemma]{Definition}
\tcbset{statementbox/.style={enhanced,colback=black!2,colframe=black!2,boxrule=0pt,arc=0pt,outer arc=0pt,left=9pt,right=9pt,top=8pt,bottom=8pt,before skip=10pt,after skip=7pt,pad at break*=3pt}}
\tcolorboxenvironment{lemma}{statementbox}
\tcolorboxenvironment{theorem}{statementbox,colback=black!3}
\tcolorboxenvironment{proposition}{statementbox}
\tcolorboxenvironment{corollary}{statementbox}
\tcolorboxenvironment{definition}{statementbox}

\newcommand{\one}{\mathbb I}
\newcommand{\bb}{\bm b}
\newcommand{\by}{\bm y}
\newcommand{\HH}{\mathcal H}
\newcommand{\tr}{\operatorname{tr}}
\newcommand{\id}{\operatorname{id}}
\newcommand{\ket}[1]{\lvert #1\rangle}
\newcommand{\bra}[1]{\langle #1\rvert}
\newcommand{\proj}[1]{\ket{#1}\!\bra{#1}}
\newcommand{\bj}{\bm j}
\newcommand{\bk}{\bm k}
\newcommand{\bu}{\bm u}
\newcommand{\bv}{\bm v}
\newcommand{\bw}{\bm w}
\newcommand{\bz}{\bm z}
\newcommand{\bx}{\bm x}
\newcommand{\ba}{\bm a}
\newcommand{\be}{\bm e}
\newcommand{\bzero}{\bm 0}
\newcommand{\bpsi}{\bm\psi}
\newcommand{\bPsi}{\bm\Psi}
\newcommand{\bPhi}{\bm\Phi}
\newcommand{\bS}{\bm S}

\newcommand{\reg}[1]{\text{\texttt{#1}}}
\newcommand{\aff}{\mathbf 1}

\begin{document}
\thispagestyle{plain}
\begin{center}
{\LARGE\bfseries Contextuality is not sufficient for magic state distillation\par}
\vspace{7pt}
{\large Nadish de Silva\textsuperscript{1}\qquad Michael Zurel\textsuperscript{2,3}\par}
\vspace{5pt}
{\small
\textsuperscript{1}Department of Mathematics, Simon Fraser University, Burnaby, Canada\\
\textsuperscript{2}Institute for Quantum Computing, University of Waterloo, Waterloo, Canada\\
\textsuperscript{3}Department of Applied Mathematics, University of Waterloo, Waterloo, Canada\par}
\end{center}
\vspace{5pt}

\renewcommand{\abstractname}{\vspace{-2\baselineskip}}
\begin{abstract}
\noindent
Contextuality is a nonclassical behaviour exhibited by quantum systems which is hypothesised to play a vital role in realising quantum computational advantages. On odd-dimensional qudits, Wigner function negativity characterises contextuality with respect to stabiliser measurements. Veitch et al.  conjectured in 2012 that every Wigner-negative state is distillable to a \textit{magic state} that enables universal quantum computation. Prakash and Gupta made progress on this question by showing that, for each finite length, there exist contextual states that cannot be distilled to a pure nonstabiliser state by any distillation routine using stabiliser codes up to that length. 

We disprove the conjecture of Veitch et al. by exhibiting Wigner-negative states, on any number of qudits of any odd dimension, from which no pure nonstabiliser state can be distilled, even with arbitrarily many copies and postselection. The proof adapts the recent method of Kitzinger et al. used to establish the existence of multiqubit bound magic states.
\end{abstract}

\section{Introduction}

Magic state distillation is the procedure by which many copies of a noisy resource state can be converted into useful resource states that promote a device able to perform stabiliser operations to a universal quantum computer~\cite{BravyiKitaev2005}. Veitch, Ferrie, Gross, and Emerson showed that, for qudits of odd-prime dimension, a state with a nonnegative discrete Wigner function cannot be distilled to a pure nonstabiliser state~\cite{VeitchEmerson2012}. This result is easily extended to qudits of any odd dimension. They also conjectured that every Wigner-negative state can be distilled to a useful resource for universality. Howard, Wallman, Veitch, and Emerson linked this question to contextuality by demonstrating the equivalence of Wigner negativity of a state with that of contextuality with respect to stabiliser measurements for odd-prime-dimensional qudits~\cite{HowardEmerson2014}; Delfosse et al. extended this equivalence to qudits of arbitrary odd dimension~\cite{DelfosseRaussendorf2017}. The conjecture of Veitch et al. thus asks whether contextuality, already shown by Howard et al. to be necessary for universality by state distillation, is also sufficient.

Prakash and Gupta showed that, for each finite stabiliser code length, there exist contextual states that cannot be distilled to a pure nonstabiliser one-qudit state by any distillation routine using codes up to that length~\cite{PrakashGupta2020}. Their states depend on the bound on the code length. On the other hand, our counterexample is a fixed state that cannot be distilled to a pure nonstabiliser state using any stabiliser protocol. For each pure nonstabiliser target state, the fidelity obtainable by distillation stays bounded away from one, however many copies are available and however small a success probability is accepted. This construction applies to any number of qudits of any odd dimension.

Our starting point is the strategy of Kitzinger, Eisert, and Kunjwal for constructing multiqubit bound magic states~\cite{KitzingerKunjwal2026}. They identify a convex family of multiqubit states that is closed under tensor products and stabiliser operations. They then show that the fidelity with respect to a pure magic state obtainable from states in this family is strictly less than $1$, and they show that this family contains nonstabiliser states. Similarly, we construct a family of qudit states based on a test performed on two copies of the state, which has the same properties as the above family of multiqubit states. Furthermore, we show that it contains Wigner-negative states, thus establishing the existence of contextual bound magic states.

The rest of this paper is structured as follows. First, in Section~\ref{sec:background} we introduce some conventions and background material. In Section~\ref{sec:mainresult}, we state and prove our main result. This includes introducing the two-copy test, showing that the convex hull of states passing this test is closed under tensor products and stabiliser protocols, showing there exist passing Wigner-negative states, and showing, with respect to any pure nonstabiliser state, all states in the convex hull of passing states have fidelity bounded by a constant strictly less than one. Section~\ref{sec:strange} determines the maximum fidelity with the qutrit Strange state that is attainable by distillation with input states passing the two-copy test.  Section~\ref{sec:conclusions} contains brief concluding remarks.

\section{Background}\label{sec:background}

\subsection{Conventions and notation}\label{sec:notation}
Fix an odd integer $d\ge3$ to be the Hilbert space dimension of the qudits, and write $\omega=e^{2\pi i/d}$. For a register of $n\ge1$ qudits we use the notation $\HH=(\mathbb C^d)^{\otimes n}$ for the $n$-qudit Hilbert space. Let $V=G\times G$ be the symplectic phase space associated to the $n$-qudit system, where $G=\mathbb Z_d^n$ indexes its computational basis $\{\ket{\bj}:\bj\in G\}$. Denote by $D=d^n$ the dimension of $\HH$. When several register sizes occur together, a subscript gives the number of qudits, as in $\HH_r$, $G_r$ and $V_r$ for $r$ qudits. We also write $\HH_{\reg K}$ for the Hilbert space of a named register $\reg K$.

A state is a positive semidefinite operator on $\HH$ with unit trace. We write $\one$ for the identity operator and $\proj{\bpsi}$ for the pure state associated with a unit vector $\ket{\bpsi}\in\HH$. For each $\bu=(\bz,\bx)\in V$, the Pauli operator $T_{\bu}$ acts on computational basis states by
\[
        T_{\bu}\ket{\bj}=\omega^{\bz\cdot(\bj+\bx/2)}\ket{\bj+\bx}.
\]
All arithmetic on the labels in $G$ and $V$ is in $\mathbb{Z}_d$, in particular, $1/2$ is the inverse of $2$ in $\mathbb Z_d$.

A pure \emph{stabiliser state} is the rank one projector onto the joint eigenspace of a maximal group of commuting Pauli gates indexed by a subgroup of $V$ of order $D$. A \emph{stabiliser mixture} is a convex combination of such states. Clifford unitaries map Pauli gates to other Pauli gates, up to phases, under conjugation. In other words, the Clifford group is the subgroup of the unitary group that normalises the Pauli group, $\{\omega^aT_{\bu}:a\in\mathbb Z_d,\ \bu\in V\}$. A finite \emph{stabiliser protocol} is a protocol constructed from the following operations: (1)~appending stabiliser states, (2)~applying Clifford unitaries, (3)~projectively measuring Paulis, and (4)~discarding qudits. Such protocols may use randomness, choose later instructions based on earlier measurement outcomes, and may declare failure. A \emph{stabiliser channel} is the completely positive trace-preserving map associated to a stabiliser protocol that always returns a designated register.

For consistency with Refs.~\cite{VeitchEmerson2012,KitzingerKunjwal2026}, a \emph{magic state} is a state outside the convex hull of pure stabiliser states. A \emph{universal resource state} is a state whose copies, together with stabiliser operations, enable universal computation. A \emph{bound magic state} is a magic state that cannot be distilled to a pure universal resource state.

\subsection{The Wigner function and contextuality}\label{sec:phase}

The parity operator $A_{\bzero}$ acts on computational basis states by $A_{\bzero}\ket{\bj}=\ket{-\bj}$. The phase space point operator associated to $\bv\in V$ is $A_{\bv}=T_{\bv}A_{\bzero}T_{\bv}^{\dagger}$. For a Hermitian operator $Q$ on $\HH$, its Wigner function is $W_Q(\bv)=D^{-1}\tr(A_{\bv}Q)$. A state $\rho$ is called \emph{Wigner-negative} if $W_\rho$ takes at least one negative value. A pure state $s$ has a nonnegative Wigner function if and only if it is a stabiliser state~\cite{Gross2006}. In that case, $W_s=D^{-1}\aff_{\ba+L}$, where $\aff_{\ba+L}$ is the indicator function of a coset of an isotropic subgroup $L\subset V$ of order $D$.

The phase space point operators and the Wigner function have the following properties (see Ref.~\cite{Gross2006} for details). The operators $A_{\bv}$ are Hermitian involutions of trace one, with $-\one\preceq A_{\bv}\preceq\one$. They form a basis for the real vector space of Hermitian operators on $\HH$ satisfying the orthogonality relation $\tr(A_{\bu}A_{\bv})=D\delta_{\bu,\bv}$. In particular, any Hermitian operator $Q$ can be expanded in this basis as
\[
 Q=\sum_{\bv\in V}W_Q(\bv)A_{\bv},\qquad \text{with}\qquad
 \sum_{\bv}W_Q(\bv)=\tr Q,\qquad \text{and} \qquad \sum_{\bv}A_{\bv}=D\one.
\]
The transposes of the phase space point operators in the computational basis are $A_{\bv}^{\mathsf T}=A_{\bar{\bv}}$, where $\bar{\bv}=(-\bz,\bx)$ for $\bv=(\bz,\bx)\in V$. For two registers of $r$ and $s$ qudits, a joint phase-space point specifies a point $\bu\in V_r$ on the first register and a point $\bv\in V_s$ on the second. The corresponding operator on the joint Hilbert space is $A_{(\bu,\bv)}=A_{\bu}\otimes A_{\bv}$. Tracing out the second register amounts to summing over its phase-space points, so $W_{\tr_2 Q}(\bu)=\sum_{\bv}W_Q(\bu,\bv)$.

We study \emph{contextuality} with respect to joint measurements of commuting Pauli observables. A noncontextual model is a global probability distribution over hidden variables--deterministic assignments of outcomes to every Pauli observable--that reproduce the operational joint outcome probabilities from every choice of commuting set of Pauli observables. On two or more qudits, such a model exists exactly when the Wigner function is nonnegative~\cite{DelfosseRaussendorf2017}. For one qudit, we adjoin an ancillary maximally mixed state $\one/d$, as in~\cite{HowardEmerson2014}; the joint state is Wigner-negative if and only if the original one-qudit state is. 

\subsection{Distillability}

\begin{definition}[Distillability]\label{def:distill}
A state $\rho$ is \emph{distillable to} a state $\tau$ if, for every $\varepsilon>0$, some finite stabiliser protocol on finitely many independent copies of $\rho$ declares success with positive probability and returns, conditional on success, a state $\sigma$ with $\frac12\|\sigma-\tau\|_1<\varepsilon$.
\end{definition}

With \(Q=\sigma-\tau\), the trace distance is \(\tfrac12\|Q\|_1=\tfrac12\operatorname{tr}\sqrt{Q^\dagger Q}\). Success means that the classical outcomes of the measurements lie in a prespecified set. Both the number of copies of the input state and the success probability may depend on $\varepsilon$. For a pure target $\tau=\proj{\bpsi}$, this definition is equivalent to attaining squared fidelity $\bra{\bpsi}\sigma\ket{\bpsi}$ arbitrarily close to one~\cite{NielsenChuang2010}.

\begin{lemma}[Reduction to stabiliser channels]\label{lem:repeat}
Every conditional output obtainable from copies of a fixed source can be approximated arbitrarily closely in trace distance by outputs of stabiliser channels on additional copies of that source.
\end{lemma}
\begin{proof}
Suppose a protocol on $N$ copies succeeds with probability $p>0$ and returns $\sigma$ on success. Run it independently on $t$ disjoint blocks of $N$ copies. Return the first successful output, or a fixed stabiliser state $\tau$ on the target register if every attempt fails. This stabiliser channel has output
\[
         \bigl[1-(1-p)^t\bigr]\sigma+(1-p)^t\tau .
\]
Its trace distance from $\sigma$ is at most $(1-p)^t$, which tends to zero as $t$ increases.
\end{proof}

\section{Contextual bound magic states}\label{sec:mainresult}

We can now state our main result.

\begin{theorem}[Main theorem]\label{thm:main}
For every odd qudit dimension $d\ge3$ and every $n\ge1$, there is a Wigner-negative $n$-qudit state $\rho_{d,n}$ with the following property. For each $k\ge1$ and each pure nonstabiliser target state $\ket{\bpsi}\in\mathcal{H}_k$, there is a constant $c_{\bpsi}<1$ depending only on the target, such that every conditional output $\sigma$ on $k$ qudits obtained from copies of $\rho_{d,n}$ by a finite stabiliser protocol with positive success probability satisfies
\[
    \bra{\bpsi}\sigma\ket{\bpsi}\le c_{\bpsi}.
\]
\end{theorem}

The theorem also excludes distillation to a mixed universal resource state. To see this, suppose that $\rho_{d,n}$ were distillable to such a resource $\tau$, and fix a pure nonstabiliser target and an accuracy $\eta>0$. Universality and Lemma~\ref{lem:repeat} give a stabiliser channel using some finite number $r$ of copies of $\tau$ whose output is within trace distance $\eta/2$ of the target. Prepare each resource copy independently from $\rho_{d,n}$ to trace distance $\delta<\eta/(2r)$, conditioning on all $r$ preparations succeeding. The joint resource error is at most $r\delta$, so contractivity and the triangle inequality place the final output within trace distance $\eta/2+r\delta<\eta$ of the target~\cite{NielsenChuang2010}. Since $\eta$ is arbitrary, this contradicts the theorem.

The rest of this section is devoted to proving this theorem. The proof uses the convex hulls of sets of states passing a certain test on two copies of the state. We show that these convex hulls are closed under tensor products and stabiliser protocols, contain Wigner-negative states, and have fidelity bounded away from one for each fixed pure nonstabiliser target state. Taken together, these properties establish the theorem.

\subsection{The two-copy test}\label{sec:test}

Consider the unitary $B$ acting on two registers of the same size, defined by its action on the computational basis as
\[
 B\ket{\bj,\bk}=
 \left|\frac{\bj+\bk}{2}\right\rangle_{\reg S}
 \left|\frac{\bj-\bk}{2}\right\rangle_{\reg D}.
\]
We refer to the registers $\texttt{S}$ and $\texttt{D}$ as the sum and difference registers. For the case $n=1$, this is the unitary of~\cite[Eq.~(35)]{BuJaffe2025}. Now consider the following procedure: first, apply the unitary $B$ to two copies of a state, and then measure the sum register in an arbitrary orthonormal basis. A state passes if, for every measurement basis on the sum register and every outcome of positive probability, the conditional state on the difference register has a nonnegative Wigner function. This is formalised by the following definition.

\begin{definition}[Passing states]\label{def:test}
    For any $P\succeq0$ on $\HH$, let $\Omega_P=B(P\otimes P)B^\dagger$. Expanding the difference register in the phase space point operator basis, we have
    \begin{equation}\label{eq:test}
        \Omega_P=\sum_{\bv\in V}M_{\bv}(P)\otimes A_{\bv},
    \end{equation}
    where $M_{\bv}(P)=D^{-1}\tr_{\reg D}\!\left[(\one_{\HH_{\reg S}}\otimes A_{\bv})\Omega_P\right]$. The operator $P$ \emph{passes the two-copy test} if $M_{\bv}(P)$ is positive semidefinite for every $\bv$. We write $\mathcal P_n$ for the set of $n$-qudit states that pass and $\mathcal C_n=\operatorname{conv}(\mathcal P_n)$ for the set of all finite convex combinations of states in $\mathcal P_n$.
\end{definition}

This definition is equivalent to the description given above. To see this, note that since $M_{\bv}(tP)=t^2M_{\bv}(P)$, if $P$ passes then so does $tP$ for every $t>0$. Then, for a state $\rho$ and a sum-register measurement outcome $\ket{\bm\phi}$, the unnormalised conditional state on $\reg D$ is \({}_{\reg S}\!\bra{\bm\phi}\Omega_\rho\ket{\bm\phi}_{\reg S}\). By~\eqref{eq:test}, its Wigner coefficient at $\bv$ is $\bra{\bm\phi}M_{\bv}(\rho)\ket{\bm\phi}$. Normalisation preserves its sign, so requiring nonnegativity for every unit $\ket{\bm\phi}$ is equivalent to $M_{\bv}(\rho)\succeq0$.

The convex hull accounts for mixtures produced by classical randomness and forgotten measurement outcomes. Before continuing, we establish some basic properties of the sets $\mathcal{P}_n$ and $\mathcal{C}_n$. We first establish closure under tensor products for states in $\mathcal{P}_n$, and show that every pure stabiliser state passes. These properties imply that the families $\mathcal C_n$ contain all stabiliser mixtures and are closed under tensor products.

\begin{lemma}[Closure under tensor products]\label{lem:inputs}
    Tensor products of passing states pass.
\end{lemma}

\begin{proof}
On a product of two registers, $B$ takes sums and differences separately in each register. Hence $\Omega_{\alpha\otimes\beta}=\Omega_\alpha\otimes\Omega_\beta$ after regrouping tensor factors. Since phase space point operators satisfy $A_{(\bu,\bv)}=A_{\bu}\otimes A_{\bv}$, the coefficients in Eq.~\eqref{eq:test} satisfy
\[
    M_{(\bu,\bv)}(\alpha\otimes\beta)=M_{\bu}(\alpha)\otimes M_{\bv}(\beta).
\]
If $\alpha$ and $\beta$ pass, each operator on the right is positive semidefinite, and hence, so is the operator on the left.
\end{proof}

\begin{lemma}[Stabiliser states pass]\label{lem:stabiliserspass}
    Pure stabiliser states pass the two-copy test.
\end{lemma}

\begin{proof}
From $A_{(\bz,\bx)}=T_{(\bz,\bx)}A_{\bzero}T_{(\bz,\bx)}^\dagger$, the action of the phase space point operators on a computational basis state is
\begin{equation}\label{eq:phase-action}
    A_{(\bz,\bx)}\ket{\bx+\bj}=\omega^{-2\bz\cdot\bj}\ket{\bx-\bj}.
\end{equation}
Write $\ba=\bu+\bv$ and $\bb=\bu-\bv$, with $\bu=(\bz,\bx)$ and $\bv=(\bw,\by)$. Since
\[
 B^\dagger\ket{\bx+\bj,\by+\bk}
 =\ket{(\bx+\by)+(\bj+\bk),\,(\bx-\by)+(\bj-\bk)},
\]
applying Eq.~\eqref{eq:phase-action} to the two factors and then applying $B$ gives
\begin{align*}
 B(A_{\ba}\otimes A_{\bb})B^\dagger\ket{\bx+\bj,\by+\bk}
 &=\omega^{-2[(\bz+\bw)\cdot(\bj+\bk)+(\bz-\bw)\cdot(\bj-\bk)]}
     \ket{\bx-\bj,\by-\bk}\\
 &=\omega^{-4\bz\cdot\bj}\,\omega^{-4\bw\cdot\bk}\ket{\bx-\bj,\by-\bk}\\
 &=(A_{(2\bz,\bx)}\otimes A_{(2\bw,\by)})\ket{\bx+\bj,\by+\bk}.
\end{align*}
The last equality is again Eq.~\eqref{eq:phase-action}. Therefore, defining the map $g:V\to V$ by $g(\bz,\bx)=(2\bz,\bx)$, the two phase space point operators appearing here are $A_{g(\bu)}$ and $A_{g(\bv)}$. As $\bj,\bk$ vary, the input states form a basis. Therefore, for all $\ba,\bb\in V$,
\begin{equation}\label{eq:conjugate}
 B(A_{\ba}\otimes A_{\bb})B^\dagger
 = A_{g((\ba+\bb)/2)}\otimes A_{g((\ba-\bb)/2)} .
\end{equation}

Expanding $P=\sum_{\ba}W_P(\ba)A_{\ba}$ in both factors of $P\otimes P$, Eq.~\eqref{eq:conjugate} and the change of variables $(\ba,\bb)=(\bu+\bv,\bu-\bv)$ give
\[
    \Omega_P=\sum_{\bv}\left[\sum_{\bu}W_P(\bu+\bv)W_P(\bu-\bv)\,A_{g(\bu)}\right]\otimes A_{g(\bv)}.
\]
Since $g$ is a bijection, comparison with~\eqref{eq:test} identifies the coefficient in brackets as
\begin{equation}
    M_{g(\bv)}(P) = \sum_{\bu}W_P(\bu+\bv)W_P(\bu-\bv)\,A_{g(\bu)}.\label{eq:coordinates}
\end{equation}
Taking its Wigner coefficient at $g(\bu)$ gives
\begin{equation}
    W_{M_{g(\bv)}(P)}(g(\bu)) = W_P(\bu+\bv)W_P(\bu-\bv).\label{eq:product-wigner}
\end{equation}

The Wigner function of a pure stabiliser state $s$ is $W_s=D^{-1}\aff_{\ba+L}$ for a subgroup $L\subseteq V$ of order $D$. Since $2$ is invertible on $L$,
\[
 \bu+\bv,\ \bu-\bv\in\ba+L
 \quad\Longleftrightarrow\quad
 \bu\in\ba+L,\quad \bv\in L .
\]
Thus~\eqref{eq:coordinates} gives one common coefficient $M_{g(\bv)}(s)$ for all $D$ points $\bv\in L$, and zero for $\bv\notin L$. To identify the common coefficient, take the partial trace over $\reg D$ in~\eqref{eq:test}. Each $A_{\bv}$ has trace one, so the common coefficient is $D^{-1}\tr_{\reg D}\Omega_s\succeq0$.
\end{proof}

\subsection{Closure under stabiliser protocols}\label{sec:preserve}

To prove that the convex hulls of the sets of passing states are closed under stabiliser protocols, we first show that they are closed under partial projection onto Bell states, and we then show that this is sufficient to establish closure under arbitrary stabiliser protocols. Finally, a stabiliser channel may average over measurement outcomes. We therefore prove that its output on a passing input is a convex combination of passing states. We then use Lemma~\ref{lem:repeat} to obtain the same conclusion when the protocol conditions on success.

Let $\reg A$ and $\reg B$ each contain $n$ qudits, and let $\reg K$ be the output register of $k$ qudits. Postselecting the Bell state on $\reg{AB}$ is described by the map
\[
 L=\bra{\bPhi}_{\reg{AB}}\otimes\one_{\HH_{\reg K}}
   \colon\HH_{2n+k}\longrightarrow\HH_k,\qquad
 \ket{\bPhi}_{\reg{AB}}=\frac1{\sqrt D}\sum_{\bj\in G}\ket{\bj}_{\reg A}\ket{\bj}_{\reg B}.
\]
When the joint state on $\reg{ABK}$ is $P$, the unnormalised output on $\reg K$ is $LPL^\dagger$.

\begin{lemma}[Bell projection preserves passing]\label{lem:bell}
    If $P\succeq0$ passes on $\reg{ABK}$, then $Q=LPL^\dagger$ passes on $\reg K$.
\end{lemma}

\begin{proof}
A basis label for \emph{one copy} of $\reg{ABK}$ is a triple $\bx=(\ba,\bb,\bk)$, where $\ba,\bb\in G$ and $\bk\in G_k$. The Bell state formula gives
\[
 L\ket{\ba,\bb,\bk}=\frac{\delta_{\ba,\bb}}{\sqrt D}\ket{\bk}.
\]
Now take two copies, with labels $\bx_i=(\ba_i,\bb_i,\bk_i)$ for $i=1,2$. Write $\ba_\pm=(\ba_1\pm\ba_2)/2$, and likewise for $\bb_\pm,\bk_\pm$. The change of coordinates acts on these two triples by
\[
 B_{2n+k}\bigl(\ket{\bx_1}\otimes\ket{\bx_2}\bigr)
 =\underbrace{\ket{\ba_+,\bb_+,\bk_+}}_{\text{sum register}}
 \otimes\underbrace{\ket{\ba_-,\bb_-,\bk_-}}_{\text{difference register}} .
\]
We claim that, as maps from $\HH_{2n+k}^{\otimes2}$ to $\HH_k^{\otimes2}$,
\begin{equation}\label{eq:bellmove}
 B_k(L\otimes L)=(L\otimes L)B_{2n+k}.
\end{equation}
On the left, $L$ acts on each original triple. On the right, $L$ acts on the sum triple and on the difference triple. The two basis actions are
\begin{align*}
 B_k(L\otimes L)\bigl(\ket{\bx_1}\otimes\ket{\bx_2}\bigr)
 &=\frac{\delta_{\ba_1,\bb_1}\delta_{\ba_2,\bb_2}}{D}\,
       \ket{\bk_+}\otimes\ket{\bk_-},\\
 (L\otimes L)B_{2n+k}\bigl(\ket{\bx_1}\otimes\ket{\bx_2}\bigr)
 &=\frac{\delta_{\ba_+,\bb_+}\delta_{\ba_-,\bb_-}}{D}\,
       \ket{\bk_+}\otimes\ket{\bk_-}.
\end{align*}
The change of coordinates is invertible, so $(\ba_1,\ba_2)=(\bb_1,\bb_2)$ if and only if $(\ba_+,\ba_-)=(\bb_+,\bb_-)$. The scalar factors agree, proving~\eqref{eq:bellmove}.

Since $Q=LPL^\dagger$, applying~\eqref{eq:bellmove} to the two copies in the test gives
\begin{equation}\label{eq:belltest}
 \Omega_Q=(L\otimes L)\,\Omega_P\,(L\otimes L)^\dagger.
\end{equation}
To read off the coefficients of $\Omega_Q$, expand
\[
 \Omega_P=\sum_{\bu,\bv,\bw}M_{(\bu,\bv,\bw)}(P)
       \otimes (A_{\bu}\otimes A_{\bv}\otimes A_{\bw}),
 \qquad \bu,\bv\in V,\quad \bw\in V_k.
\]
On the difference triple, the Bell state formula gives
\begin{align*}
 L(A_{\bu}\otimes A_{\bv}\otimes A_{\bw})L^\dagger
 &=\bra{\bPhi}(A_{\bu}\otimes A_{\bv})\ket{\bPhi}\,A_{\bw}\\
 &=D^{-1}\tr(A_{\bu}^{\mathsf T}A_{\bv})A_{\bw}
 =\delta_{\bar{\bu},\bv}\,A_{\bw}.
\end{align*}
Thus only terms with $\bv=\bar{\bu}$ contribute. On the sum triple, each of their coefficients is multiplied by $L$ on the left and by $L^\dagger$ on the right. The coefficient of $A_{\bw}$ in~\eqref{eq:belltest} is therefore
\[
 M_{\bw}(Q)=\sum_{\bu\in V}L\,M_{(\bu,\bar{\bu},\bw)}(P)\,L^\dagger .
\]
Each summand is positive semidefinite because $P$ passes. It follows that $Q$ passes.
\end{proof}

\begin{theorem}[Channel preservation]\label{thm:preserve}
If $\mathcal E$ is a stabiliser channel from $n$ to $k$ qudits, then $\mathcal E(\mathcal C_n)\subseteq\mathcal C_k$.
\end{theorem}
\begin{proof}
By linearity of $\mathcal E$ and convexity of $\mathcal C_k$, it suffices to take a passing input state $\rho$ on $\reg A$. We will express $\mathcal E(\rho)$ as a convex combination of passing states on $\reg K$.

First, we express the channel output as a Bell projection. Prepare a Bell state on two further $n$-qudit registers $\reg B,\reg C$ and apply $\mathcal E$ to $\reg C$, with output register $\reg K$. The resulting state on $\reg{BK}$ is the normalised Choi state
\[
 J_{\mathcal E}=(\id_{\reg B}\otimes\mathcal E)(\proj{\bPhi}_{\reg{BC}}).
\]
Start with $\rho$ on $\reg A$ and $J_{\mathcal E}$ on $\reg{BK}$. With the reference register first and the Choi state normalised to trace one, the Bell projection on $\reg{AB}$ gives the reconstruction formula~\cite{Watrous2018}
\begin{equation}\label{eq:choi}
 \mathcal E(\rho)=D^2L(\rho\otimes J_{\mathcal E})L^\dagger.
\end{equation}
To check the scalar, perform the Bell projection before applying $\mathcal E$. For any input ket $\ket{\bpsi}$ the Bell state formula gives
\[
 (\bra{\bPhi}_{\reg{AB}}\otimes\one_{\HH_{\reg C}})
 (\ket{\bpsi}_{\reg A}\otimes\ket{\bPhi}_{\reg{BC}})
 =D^{-1}\ket{\bpsi}_{\reg C}.
\]
For a pure input, taking the outer product gives the same factor $D^{-1}$ on each side. By linearity the result for any state $\rho$ is $D^{-2}\rho$ on $\reg C$. The projection on $\reg{AB}$ and the channel on $\reg C$ act on separate registers, so either order gives $D^{-2}\mathcal E(\rho)$ on $\reg K$.

Next, apply the previously derived lemmas to each Choi component in Eq.~\eqref{eq:choi}. The Bell state is a pure stabiliser state, fixed by equal shifts and opposite phases on its two registers. Applying a stabiliser channel to one register therefore gives a stabiliser mixture
\[
 J_{\mathcal E}=\sum_j p_j s_j,\qquad p_j\ge0,\qquad\sum_j p_j=1,
\]
where each $s_j$ is a pure stabiliser state on $\reg{BK}$. Indeed, stabiliser preparations, Clifford gates and Pauli measurements with a specified outcome preserve pure stabiliser states after normalisation~\cite{deBeaudrap2013}. To discard qudits, one may measure them in the computational basis and forget the outcome. For each outcome the measured qudits occupy a basis state, so the remaining state is pure. Its Wigner function is the marginal of the nonnegative joint Wigner function, hence it is a stabiliser state. Averaging over outcomes and classical randomness gives the stated mixture. In prime dimension this property of the Choi state also follows from~\cite[Lemma~2]{HeimendahlGross2022}.

By Lemmas~\ref{lem:inputs} and~\ref{lem:stabiliserspass}, $s_j$ passes, and so does $\rho\otimes s_j$ on $\reg{ABK}$. By Lemma~\ref{lem:bell} the operator $Q_j=L(\rho\otimes s_j)L^\dagger$ passes on $\reg K$. Substitution in Eq.~\eqref{eq:choi} gives $\mathcal E(\rho)=D^2\sum_jp_jQ_j$.

Finally, we normalise the terms. Omit any $Q_j=0$. For each remaining term, set
\[
 \tau_j=\frac{Q_j}{\tr Q_j},
 \qquad \lambda_j=D^2p_j\tr Q_j .
\]
Positive rescaling preserves passing, so $\tau_j$ is a passing state. We have
\[
 \mathcal E(\rho)=\sum_j\lambda_j\tau_j,\qquad
 \lambda_j\ge0,\qquad \sum_j\lambda_j=\tr\mathcal E(\rho)=1.
\]
This is the required convex combination.
\end{proof}

\begin{corollary}[Preservation with postselection]\label{cor:postselect}
Suppose a finite stabiliser protocol acts on $\rho\in\mathcal C_n$. On any specified set of classical outcomes for the measurements in the protocol of positive total probability, its conditional state on the designated $k$-qudit output register belongs to $\mathcal C_k$.
\end{corollary}

\begin{proof}
Write $\sigma$ for this conditional state and $p>0$ for the probability of the specified outcomes. For each $t\ge1$, we have $\rho^{\otimes t}\in\mathcal C_{nt}$ by expanding a convex decomposition of $\rho$ and applying the product assertion of Lemma~\ref{lem:inputs}. The channel in Lemma~\ref{lem:repeat} acts on these $t$ inputs. Its output belongs to $\mathcal C_k$ by Theorem~\ref{thm:preserve} and has trace distance at most $(1-p)^t$ from $\sigma$. The test coefficients in Eq.~\eqref{eq:test} are continuous in the input, so $\mathcal P_k$ is a closed subset of the compact set of $k$-qudit states. In finite dimension the convex hull of a compact set is compact. Hence $\mathcal C_k$ contains the limit $\sigma$.
\end{proof}

\subsection{A passing Wigner-negative state}

For any number of qudits $n$ of any odd dimension $d$, define the state
\begin{equation}\label{eq:source}
 \rho_{d,n}=\frac{2D\one-3A_{\bzero}}{2D^2-3}.
\end{equation}
This state will provide the counterexample we are looking for to prove our main theorem; this is the result of the following lemma.

\begin{lemma}\label{lem:source}
    The operator $\rho_{d,n}$ is a Wigner-negative state that passes the two-copy test.
\end{lemma}

\begin{proof}
First we must prove that $\rho_{d,n}$ is a state. It is Hermitian since each of $\one$ and $A_{\bzero}$ are Hermitian, and it clearly has unit trace. It is also positive semidefinite since the eigenvalues of $A_{\bzero}$ are $\pm1$, and so the eigenvalues of $\rho_{d,n}$ are $(2D\pm3)/(2D^2-3)\ge0$. Second, the value of the Wigner function at the origin is
\begin{equation*}
    W_{\rho_{d,n}}(\bzero)=\frac{1}{D}\tr(A_{\bzero}\rho_{d,n})=\frac{2D\tr(A_{\bzero})-3\tr(A_{\bzero}^2)}{D(2D^2-3)}=\frac{-1}{2D^2-3}<0.
\end{equation*}
Therefore, $\rho_{d,n}$ is Wigner-negative.

Lastly, we show that $\rho_{d,n}$ passes the two-copy test. Its Wigner
function is
\[
    W_{\rho_{d,n}}(\bu)=\frac{2-3\delta_{\bu,\bzero}}{2D^2-3}.
\]
Fix $\bv\ne\bzero$. The product $W_{\rho_{d,n}}(\bu+\bv)W_{\rho_{d,n}}(\bu-\bv)$ equals $4/(2D^2-3)^2$ except at $\bu=\bv$ and $\bu=-\bv$, where it equals $-2/(2D^2-3)^2$. These two points are distinct because $d$ is odd. Since $g$ is a bijection, $\sum_{\bu}A_{g(\bu)}=D\one$, so Eq.~\eqref{eq:coordinates} gives
\begin{align*}
 M_{g(\bv)}(\rho_{d,n}) = \frac{4D\one-6\bigl(A_{g(\bv)}+A_{g(-\bv)}\bigr)}{(2D^2-3)^2} \succeq \frac{4(D-3)}{(2D^2-3)^2}\one\succeq0,
\end{align*}
where we used $A_{\bu}\preceq\one$ and $D\ge3$. For $\bv=\bzero$, the product is $W_{\rho_{d,n}}(\bu)^2$. It equals $4/(2D^2-3)^2$ except at $\bu=\bzero$, where it equals $1/(2D^2-3)^2$. Hence
\[
    M_{\bzero}(\rho_{d,n})=\frac{4D\one-3A_{\bzero}}{(2D^2-3)^2}\succeq\frac{4D-3}{(2D^2-3)^2}\one\succeq0.
\]
Thus every coefficient is positive semidefinite, and $\rho_{d,n}$ passes the two-copy test.
\end{proof}

\subsection{Fidelity bound}

Here we use the single-register notation introduced in Section~\ref{sec:notation} for the target space $\HH$. For a fixed pure target state $\ket{\bpsi}\in\HH$, define $\ket{\bPsi}=B(\ket{\bpsi}\otimes\ket{\bpsi})$ and $\gamma_{\bpsi}=\tr_{\reg D}\proj{\bPsi}$.

\begin{lemma}[Fidelity of a passing state]\label{lem:fidelity}
Every passing state $\tau$ on $\HH$ satisfies
$\bra{\bpsi}\tau\ket{\bpsi}\le\sqrt{\lambda_{\max}(\gamma_{\bpsi})}$.
\end{lemma}

\begin{proof}
By Eq.~\eqref{eq:test}, we have $\mu=\tr_{\reg D}\Omega_\tau=\sum_{\bv}M_{\bv}(\tau)$. Since each $A_{\bv}\preceq\one_{\HH_{\reg D}}$ and $\tau$ passes,
\[
       \mu\otimes \one_{\HH_{\reg D}}-\Omega_\tau
          =\sum_{\bv} M_{\bv}(\tau)\otimes(\one_{\HH_{\reg D}}-A_{\bv})\succeq0 .
\]
Taking the expectation in $\ket{\bPsi}$ gives
\[
    (\bra{\bpsi}\tau\ket{\bpsi})^2
      =\bra{\bPsi}\Omega_\tau\ket{\bPsi}
      \le\tr(\gamma_{\bpsi}\mu)\le\lambda_{\max}(\gamma_{\bpsi}),
\]
where the last inequality uses $\tr\mu=1$.
\end{proof}

\begin{lemma}[Strictness of the ceiling]\label{lem:strict}
If $\ket{\bpsi}$ is a pure nonstabiliser target, then $\gamma_{\bpsi}$ is mixed.
\end{lemma}

\begin{proof}
For odd prime $d$ this is the pure self-convolution criterion of~\cite[Lemma~22]{BuJaffe2025}. For general odd $d$, let $s=\proj{\bpsi}$. Swapping the two copies fixes $\ket{\bpsi}\otimes\ket{\bpsi}$, and in sum and difference coordinates this swap is $\one_{\HH_{\reg S}}\otimes A_{\bzero}$. Hence $(\one_{\HH_{\reg S}}\otimes A_{\bzero})\ket{\bPsi}=\ket{\bPsi}$, so Eq.~\eqref{eq:test} gives $D M_{\bzero}(s)=\gamma_{\bpsi}$. Evaluating~\eqref{eq:product-wigner} at $\bv=\bzero$ now gives
\begin{equation}\label{eq:square}
                    W_{\gamma_{\bpsi}}(g(\bu))=D\,W_s(\bu)^2 .
\end{equation}
If $\gamma_{\bpsi}$ were pure, its nonnegative Wigner function would have exactly $D$ nonzero values, all $1/D$. Equation~\eqref{eq:square} would imply that $W_s$ has exactly $D$ nonzero values, each $\pm1/D$. Their sum is one, so every sign is positive. Nonnegativity would imply that $s$ is a stabiliser state.
\end{proof}

\subsection{Proof of main result}

\begin{proof}[Proof of Theorem~\ref{thm:main}]
By Lemma~\ref{lem:source}, $\rho_{d,n}$ is Wigner-negative and passes. Every tensor power passes by Lemma~\ref{lem:inputs}. Corollary~\ref{cor:postselect} therefore places every conditional output on $k$ qudits in $\mathcal C_k$. For a fixed pure nonstabiliser target, Lemmas~\ref{lem:fidelity} and~\ref{lem:strict} give the bound $c_{\bpsi}=\sqrt{\lambda_{\max}(\gamma_{\bpsi})}<1$ on the squared fidelity of every passing state. Since $\sigma\mapsto\bra{\bpsi}\sigma\ket{\bpsi}$ is linear, the same bound holds throughout $\mathcal C_k$.
\end{proof}

\section{The optimal fidelity with the qutrit Strange state}\label{sec:strange}

The Strange state, $\ket{\bS}=(\ket{1}-\ket{2})/\sqrt{2}$, is a single-qutrit magic state~\cite{ZurelDeSilva2026,PrakashSinghal2026,JainPrakash2020}. The Strange state spans the $-1$ eigenspace of the qutrit parity operator $A_{\bzero}$, giving
\[
    \proj{\bS}=(\one-A_{\bzero})/2,
\]
and so the state in Eq.~\eqref{eq:source} can be written as
\[
    \rho_* := \rho_{3,1} = \frac{\one+2\proj{\bS}}{5} = \frac25\proj{\bS}+\frac35\frac{\one}{3}.
\]
One copy of this state has squared fidelity $3/5$ with $\ket{\bS}$. We will show that this value is optimal, and cannot be improved with stabiliser operations and postselection, even on arbitrarily many copies.

The proof requires the following lemma.

\begin{lemma}\label{lem:qutrit}
    For $d=3$, every $\sigma\in\mathcal C_1$ satisfies $2\bra{\bS}\sigma\ket{\bS}\le 1+\bra0\sigma\ket0$.
\end{lemma}

\begin{proof}
First let $\tau\in\mathcal P_1$ and write $\tau_{bc}=\bra b\tau\ket c$. The sum-register matrix element $U={}_{\reg{S}}\!\bra0\Omega_\tau\ket0_{\reg{S}}$ has entries $U_{bc}=\tau_{bc}\tau_{-b,-c}$, since $B^\dagger(\ket0\otimes\ket b)=\ket b\otimes\ket{-b}$. In particular $U_{00}=\tau_{00}^2$ and $U_{12}=U_{21}=|\tau_{12}|^2$. For $\be=(1,0)\in V_1$, the phase space point operator $A_{\be}$ sends $\ket b$ to $\omega^{-2b}\ket{-b}$. Using $\omega+\omega^2=-1$ in~\eqref{eq:test} gives
\[
       0\le 3\bra0 M_{\be}(\tau)\ket0
           =\tr(A_{\be}U)=\tau_{00}^2-|\tau_{12}|^2 .
\]
Thus $|\tau_{12}|\le\tau_{00}$. Expanding the overlap gives
$2\bra{\bS}\tau\ket{\bS}=1-\tau_{00}-2\operatorname{Re}\tau_{12}\le1+\tau_{00}$.
Both sides are affine in the state, so the inequality extends to mixtures of passing states.
\end{proof}

The inequality in Lemma~\ref{lem:qutrit} still depends on $\bra0\sigma\ket0$. Averaging over the Clifford symmetries of the Strange state preserves its fidelity and expresses this second quantity in terms of the fidelity alone.

\begin{corollary}[Optimal Strange fidelity]\label{cor:sharp}
For every $N\ge1$, the squared fidelity with $\ket{\bS}$ obtainable from $\rho_*^{\otimes N}$ is at most $3/5$, even with postselection. Keeping one input copy attains equality.
\end{corollary}
\begin{proof}
Let $\sigma$ be any conditional output on one qutrit with positive success probability. For input $\rho_*^{\otimes N}$, Lemmas~\ref{lem:source} and~\ref{lem:inputs} and Corollary~\ref{cor:postselect} give $\sigma\in\mathcal C_1$. Put $f=\bra{\bS}\sigma\ket{\bS}$. Apply to $\sigma$ the qutrit stabiliser channel that averages over Clifford conjugations fixing $A_{\bzero}$. This twirl preserves $f$ and gives the state
\[
        \tau=f\proj{\bS}+\tfrac{1-f}{2}(\one-\proj{\bS})
\]
by the argument in Ref.~\cite[\S4.3.1]{ZurelDeSilva2026}. By Theorem~\ref{thm:preserve}, $\tau\in\mathcal C_1$. Since $\langle0\mid\bS\rangle=0$, Lemma~\ref{lem:qutrit} gives $2f\le 1+(1-f)/2$, hence $f\le3/5$. Discarding all but one copy gives $\bra{\bS}\rho_*\ket{\bS}=3/5$.
\end{proof}

In fact, the preceding proof establishes that
\[
\max_{\sigma\in\mathcal C_1}\langle \bS|\sigma|\bS\rangle=\frac35,
\]
with the maximum attained by \(\rho_*\). This is sharper than the general fidelity bound obtained in the previous section. For the Strange state, \(\gamma_{\bS}\) has eigenvalues \(1/2,1/2,0\), so that bound gives only \(\langle \bS|\sigma|\bS\rangle\le1/\sqrt2\) for \(\sigma\in\mathcal C_1\). This also identifies an interval of contextual bound magic states within the family of depolarised Strange states,
\[
\rho(\epsilon)=(1-\epsilon)|\bS\rangle\langle \bS|+\epsilon \one/3.
\]
For \(3/5\le\epsilon<3/4\), we have
\[
\rho(\epsilon)=\alpha_\epsilon\rho_*+(1-\alpha_\epsilon)\one/3,
\qquad
\alpha_\epsilon=\frac52(1-\epsilon)\in[0,1].
\]
Since both \(\rho_*\) and \(\one/3\) belong to \(\mathcal C_1\), convexity implies that \(\rho(\epsilon)\in\mathcal C_1\). The fidelity bound of the previous section therefore excludes distillation to any pure nonstabiliser state. Moreover,
\[
W_{\rho(\epsilon)}(\mathbf0)=\frac{4\epsilon-3}{9}<0
\]
for $3/5\le\epsilon<3/4$, so every state in this interval is a Wigner-negative bound magic state.

The sets $\mathcal C_n$ provide sufficient conditions for nondistillability. The present argument does not determine whether contextual bound magic states exist outside these sets, or whether depolarised Strange states can be distilled at noise levels arbitrarily close to $3/5$ from below. The sharp Strange-state bound also motivates obtaining analogous bounds for other pure nonstabiliser targets, using their Clifford symmetries to strengthen the general fidelity estimate.

\section{Conclusions}\label{sec:conclusions}

We have thus shown that there exist contextual bound magic states of any number of qudits, for any odd dimension.  This falsifies the converse of the result of Howard et al. that contextuality is necessary for universal quantum computation by magic state distillation.  Contextuality is thus not equivalent to universality as a resource in the odd qudit setting; the question remains of how to precisely characterise the set of universal resources.  A possibility is that supplementing contextuality with additional structure provides this characterisation.  The two-copy test and counterexample above suggest a starting point in the search for clues leading to this structure.

\section*{Use of large language models}
Under our direction, a commercially available LLM adapted the invariant-family argument of Kitzinger, Eisert, and Kunjwal~\cite{KitzingerKunjwal2026} to this problem and developed substantial parts of the proofs. We also used an LLM to draft and revise the manuscript. We take responsibility for the mathematical claims and their presentation.

\section*{Acknowledgements}

ND acknowledges support from the Canada Research Chairs Program and NSERC Discovery Grant RGPIN-2022-03103.

\printbibliography

\end{document}